\documentclass{aa}  

\usepackage{graphicx}
\usepackage{txfonts}
\usepackage{lipsum}
\usepackage{subcaption}
\usepackage{lscape}
\usepackage{placeins}
\usepackage{multirow}
\usepackage{natbib}
\usepackage{mathrsfs}
\usepackage[normalem]{ulem}
\usepackage{adjustbox}
\usepackage[colorlinks=true,linkcolor=blue,citecolor=blue,urlcolor=blue]{hyperref}
\usepackage[dvipsnames]{xcolor}

\begin{document} 

   \title{Taking deep breaths: modeling the variable inner disk of DQ~Tau}
   \titlerunning{Radiative transfer modeling of variable inner disk of DQ~Tau}

   \author{L. Zwicky
          \inst{1{,2}}\corrauth{lis.zwicky@csfk.org}
          \and
          \'A. K\'osp\'al\inst{1}
          \and
          P. \'Abrah\'am\inst{1,3}
          \and
          V. Akimkin\inst{4,5}
          \and
          K. V. Getman\inst{6}
          \and
          J. Forbrich\inst{7}
          \and
          B. Portilla-Revelo\inst{8}
          \and
          D. Semenov\inst{9,10}
          }

   \institute{Konkoly Observatory, HUN-REN Research Centre for Astronomy and Earth Sciences, MTA Centre of Excellence, Konkoly-Thege Mikl\'os \'ut 15-17, 1121 Budapest, Hungary
        \and
            ELTE E\"otv\"os Lor\'and University, Institute of Physics {and Astronomy}, P\'azm\'any P\'eter s\'et\'any 1/A, 1117 Budapest, Hungary
        \and
        Institute for Astronomy, University of Vienna, T\"urkenschanzstrasse 17, A-1180 Vienna, Austria
        \and
        Institute of Astronomy, Russian Academy of Sciences, 48 Pyatnitskaya St., Moscow 119017, Russia
        \and
        Main Astronomical Observatory at Pulkovo, Pulkovskoe Sh. 65/1, St. Petersburg 196140, Russia
        \and
        Department of Astronomy and Astrophysics, The Pennsylvania State University, 525 Davey Laboratory, University Park, PA 16802, USA
        \and
        Centre for Astrophysics Research, University of Hertfordshire, College Lane, Hatfield AL10 9AB, UK
        \and
        Department of Astronomy, Columbia University, 538 West 120th Street, Pupin Hall, New York, NY 10027, USA
        \and
        Zentrum für Astronomie der Universität Heidelberg, Institut für Theoretische Astrophysik, Albert-Ueberle-Str. 2, 69120 Heidelberg, Germany
        \and
            Max Planck Institute for Astronomy, K\"onigstuhl 17, 69117 Heidelberg, Germany
             }

   \date{Received XXX; accepted YYY}

  \abstract
   {Since the era of Spitzer, repeated observations of protoplanetary disks have revealed their variability in the infrared. Almost two decades later, the exact mechanisms of this variability and inner disk processes are still not well understood. DQ~Tau represents a truly unique case among such variable disks as its variability was directly linked to the orbital period of the central binary. Such predictability makes DQ~Tau a perfect object for the systematic investigation of the problem.}
   {The aim of this work is to infer changes in the inner disk of DQ~Tau by fitting the data from a recent optical-infrared monitoring program of this system. By analyzing the fit parameters and their impact on the SED we gain insight into the connection between structural changes in the inner disk and mid-infrared continuum variability.}
   {We use a parametric disk density model together with the radiative transfer code RADMC-3D to simulate spectra of DQ~Tau at four observational epochs taken over three consecutive orbital periods. We fit spectra of different epochs one by one, starting with the quiescent epoch to infer a baseline structure of the DQ~Tau. At each stage we approach it with simplest parametric but physically motivated prescriptions and add complexity if needed.}
   {We successfully fit all observational epochs. From the quiescent epoch of DQ~Tau we infer a heavily flared inner disk ($\lesssim1$\,au) with a shadowed outer disk. For the quiescent epoch, our best-fitting model places the inner disk rim at $\approx$0.13\,au, significantly different to hydrodynamical predictions of $\approx$0.3\,au. We recommend infrared interferometric observations for further constraint of inner rim structure. The remaining epochs can be fitted by introducing a parametrized low-density dust component of variable shape within the central cavity ($R < 0.13$\,au). This additional dust partially shadows the outer disk.}
   {}


   \maketitle
   \nolinenumbers
   
\section{Introduction}

Since the first multi-epoch mid-infrared observations of T~Tauri stars, variability in this spectral region became a fairly known property of a range of young stars~\citep{2009ApJ...706L.168B, 2011ApJ...728...49E, 2012ApJS..201...11K}. It has been found to occur at shortest on daily-weekly timescales and in many cases to exhibit a ``seesaw'' behavior, where emission at shorter wavelengths changes in anti-correlation with longer wavelengths~\citep{2009ApJ...704L..15M,2011ApJ...728...49E, 2012ApJS..201...11K}. Both the timescales and wavelength-dependence are important characteristics of variability and can help pinpoint its origin. Emission at different wavelengths traces different regions of the disk~\citep{2010ARA&A..48..205D}, so the wavelength-dependence tells us that when the innermost disk is brighter, the disk further from the star is dimmer and vice versa. This also rules out luminosity variability of the star or accretion columns as the sole reason, since it would raise the entire mid-IR spectrum in a correlated way~\citep{2005ApJ...620L.107M}. Each part of the disk dynamically changes on its own timescale, which is approximately the Keplerian period~\citep{2000A&A...361L..17D}. Hence, a timescale of weeks to months constrains the source of variability to the innermost disk. This also tells us that the change in the emission from outer parts is not dynamical and must instead be a change in heating of the optically thin surface layers. 

The current consensus to describe this seesaw variability is to provide a variable illumination of the outer disk through a variation of the inner disk geometry. Indeed, \citet{2011ApJ...728...49E} fitted most of their disk sample by varying the inner wall height that casts a shadow onto the outer disk. However, the reason for a change in the inner disk structure is still an open question. \citet{2011ApJ...728...49E} suggested that planet-induced disk warps could explain the variable inner-wall height and associated shadowing~\citep[see also][]{2009ApJ...704L..15M}. They also noted a possible connection between short-timescale infrared variability and crystalline-silicate abundances, suggesting that planets could be responsible for both phenomena through disk warping, shocks, and collisions. \citet{2009ApJ...704L..15M} also mention, as a solution, a variable ``puffing up'' of the inner wall due to a variable luminosity following~\citet{2001ApJ...560..957D}. Dedicated modeling of warped disks does confirm their ability to cast shadows~\citep{2019MNRAS.484.4951N, 2025A&A...698A.146K}. An alternative to warped disks is provided by the misaligned inner disks that are just as capable of producing shadows varying with their precession~\citep{2020MNRAS.493L.143N, 2024ApJ...973L..16E, 2025ApJ...991..176W}. Finally, \citet{2025ApJ...978...34X} aimed to model a drastic change observed between Spitzer/IRS\footnote{The Infrared Spectrograph of Spitzer Space Telescope} and JWST/MIRI-MRS\footnote{Medium Resolution Spectroscopy Mid-Infrared Instrument of James Webb Space Telescope} spectra of a young star T~Cha: Spitzer observations are several times brighter at shorter wavelengths and vice versa in the longer with a pivot point around 12\,$\mu$m. Their best fit model proposes that at the Spitzer epoch a thick hot wall existed, obscuring the outer disk. At the epoch of JWST, however, the wall is gone and outer disk is readily illuminated, possibly due to a recent sudden outburst that sublimated the dust in the wall. Overall, we see an abundance of possible scenarios and there is probably no single universal one but rather different scenarios, or their combinations, at work in particular cases.

In this work we wish to explore this type of variability further focusing on the case of DQ~Tau. DQ~Tau is a well-studied young close binary that consists of two nearly identical M0 stars with a combined mass of 1.2--$1.52\,M_\odot$~\citep{2016ApJ...818..156C, 2022ApJ...928...81F, 2023MNRAS.518.5072P} at a distance of 195\,pc~\citep{2021AJ....161..147B}. They orbit each other with a
period of 15.8 days on an eccentric orbit with $e = 0.56$~\citep{2016ApJ...818..156C}. At
periastron they get to each other as close as 0.06\,au and at apastron as far as 0.22\,au. They are surrounded by a common circumbinary disk of a relatively compact size~\citep[$R_{\rm c} \approx 32\,$au,][]{2019ApJ...882...49L} and moderate disk dust mass~\citep[$M_{\rm d}\approx$ 70--80$\,M_\oplus$,][]{2019AJ....157..144B, 2024A&A...685A..53G}. The binary orbit is coplanar with the disk~\citep{2016ApJ...818..156C} and has an inclination of 20\textdegree--30\textdegree\ with respect to the observer~\citep{2016ApJ...818..156C, 2023MNRAS.518.5072P}. It was found that the object displays a pulsed accretion variability that has the same period as the binary's orbital period. Near each periastron passage, the system brightens in X-ray~\citep{2023ApJ...959...98G, 2023MNRAS.518.5072P, 2026A&A...714A.499P}, UV and optical~\citep{2019ApJ...877...29M, 2022ApJ...928...81F}, infrared~\citep{2018ApJ...862...44K} and radio~\citep{2010A&A...521A..32S}. This unique predictability makes DQ~Tau a powerful tool in investigating the effect of luminosity and accretion on the inner disk. 

A dedicated monitoring program was recently performed by~\citet{2025A&A...703A..20K} using JWST/MIRI-MRS complemented with contemporaneous IRTF/SpeX\footnote{Medium-Resolution Spectrograph of NASA Infrared Telescope Facility} data. The authors captured DQ~Tau with JWST at four epochs over three orbital periods: one epoch was taken at apastron with the system in quiescence and three near periastron at different stages of the outburst. Numbering of these epochs further in the text follows the numbering in~\citet{2025A&A...703A..20K} and when the word ``epoch'' is capitalized it refers exclusively to the JWST observational epoch from this work. They also measured an accretion luminosity and estimated inner rim temperatures from optical and near-infrared measurements at the JWST epochs. They report significant variability in every aspect of the JWST spectrum: the continuum, the molecular emission lines and the silicate emission feature. The continuum exhibits seesaw behavior with pivot points in the 5--10\,$\mu$m range. The molecular lines tracing hotter regions are variable in correlation with accretion luminosity. The silicate feature appears to be also correlated with the inner rim position. The feature is brightest at apastron when the inner rim is farthest, hinting at a shadowing. The inner rim position is estimated from the temperatures and radiation field of the binary and is suggested to pulsate following the binary motion. The goal of this work is to check these suggestions using radiative transfer modeling and find or constrain the structural changes in the inner disk of DQ~Tau that can explain the results of its latest monitoring program.
\section{Model description}\label{sec:model}

To set up the disk structure, we use the three-dimensional stationary model of the disk \texttt{Disk3D} from the DiskCheF\footnote{\url{https://gitlab.com/SmirnGreg/diskchef}} package that supports separate dust density and temperature distributions for different dust species. The gas surface density of this model is set parametrically using a power law with inner and outer exponential tapers similar to~\citet{2025A&A...699A.377Z}:
\begin{equation}\label{eq:sigmag}
    \Sigma_{\rm g} (R) = \Sigma_0 \left( \frac{R}{R_{\rm c}} \right)^{-\gamma} \exp{\left( -\frac{R}{R_{\rm c}} \right)^{2-\gamma}} \exp{\left( -\frac{R_{\rm c,in}}{R} \right)^{2-\gamma_{\rm in}}}
\end{equation}

Here, $R_{\rm c}$ is the outer characteristic disk radius and $\gamma$ is the power-law exponent also controlling the outer taper. $R_{\rm c,in}$ and $\gamma_{\rm in}$ parametrize the inner taper. $\Sigma_0$ is obtained from a normalization condition:
\begin{equation}
    {M_{\rm g} = 2 \pi \int_{R_{\rm min,grid}}^{R_{\rm max}} \Sigma_{\rm g} (R)\,R dR,}
\end{equation}
where ${M_{\rm g}}$ is the disk gas mass and $R_{\rm min,grid}$ with $R_{\rm max}$ are limits of the radial grid. We set $R_{\rm max} = 400$\,au as a sufficient distance to cover the entire disk and $R_{\rm min,grid}$ as close as possible to the stars (0.13\,au for Epoch 2 and 0.08\,au for other Epochs). Since we focus on near- and mid-IR emission that traces only the inner parts of the disk, we adopt literature estimates for the values of $R_{\rm c}$, $M_{\rm g}$ or $\gamma$. For $R_{\rm c}$ we take the value of 32\,au from~\cite{2019ApJ...882...49L} and for $\gamma$ we assume a typical value of 1. As our goal is to fit the dust emission we take the disk dust mass to be $M_{\rm d} = 79\,M_\oplus$ from~\cite{2024A&A...685A..53G} and assume a standard gas-to-dust mass ratio of 100. $R_{\rm min}$ and $\gamma_{\rm in}$, however, can be inferred from the fit and we present the results in Section~\ref{sec:res}. $R_{\rm c,in}$, in turn, is calculated from $R_{\rm min}$ and $\gamma_{\rm in}$ so that gas density in the midplane reaches the minimal density in the model of $10^{-20}$ g/cm$^{3}$ at $R_{\rm min}$: $\Sigma(R_{\rm min}) = 10^{-20}{\rm\,g/cm^3} \cdot 2R_{\rm min}$. Hence, the formula for $R_{\rm c,in}$:
\begin{equation}
    R_{\rm c,in} = R_{\rm min} \left[ \ln{\frac{\Sigma_0(R_{\rm min}/R_{\rm c})^{-\gamma}}{10^{-20}{\rm\,g/cm^3} \cdot 2R_{\rm min}}} \right]^{1/(2-\gamma_{\rm in})}
\end{equation}
In this sense $\gamma_{\rm in}$ here represents the ``sharpness'' of the inner rim, i.e. how abruptly the disk ends.

The vertical structure of gas density is also set parametrically with a Gaussian profile:
\begin{equation}\label{eq:gas_dens}
    \rho_{\rm g} (R, z) = \rho_0 (R) \exp{\left(-\frac{z^2}{2H_{\rm g}^2(R)}\right)},
\end{equation}
with normalization value $\rho_0$ evaluated from the condition:
\begin{equation}\label{eq:norm_gas}
    \Sigma_{\rm g} (R) = 2 \int_0^R \rho_{\rm g}(R,z)\,dz,
\end{equation}
The upper limit is set here to $R$ as we limit the extent of the disk to $z/R=1$. The scale height is described through two parameters:
\begin{equation}
    H_{\rm g}(R) = hR \left( \frac{R}{R_c} \right)^\psi
\end{equation}
Here, $h$ is the aspect ratio and $\psi$ is the flaring parameter that sets the radial dependence of the scale height. The model allows spatial variations of these parameters to be introduced, however in the rest of the work we explore only the radial variations and assume them to be vertically and azimuthally constant. An alternative option would be to set the vertical structure using hydrostatic equilibrium assumption. However, to do so correctly would require a careful treatment of thermal balance between gas and dust as well as the inclusion of approximations of dust dynamics (e.g., dust settling). Development of such models is beyond the scope of this work and opting for a parametric approach allows us to instead incorporate these effects implicitly in the fit.

We take dust composition from the fit results of~\citet{2025A&A...703A..20K} and assume it to be the same everywhere in the disk. Grain growth and radial drift are expected to produce radial variations in the grain-size distribution~\citep{2012A&A...539A.148B, 2025MNRAS.537..691H}, but we focus here specifically on mid-IR emitting regions which, at the moment, are unresolved for this purpose. Simulating these processes is beyond the scope of this paper so we instead adopt effective region-averaged dust properties. To construct opacities we use \texttt{optool}~\citep{2021ascl.soft04010D} with the following dust types: amorphous Mg$_2$SiO$_4$~\citep[olivine-like,][]{2003A&A...408..193J}, amorphous MgSiO$_3$~\citep[pyroxene-like,][]{1998A&A...339..904J}, crystalline forsterite and enstatite~\citep{2015ApJ...798..125Z}, and amorphous silica~\citep{2007ApOpt..46.8118K}. These types, however, lack iron or carbon needed to effectively heat the dust grains by optical photons. The presence of carbon in solid state in the inner disk is highly debated~\citep{2017ApJ...845...13A}, so we mix in pure metallic iron~\citep{1996A&A...311..291H} with 11\% mass fraction. The iron mass fraction was estimated from the fit mass fractions and elemental abundances of~\citet{2024A&A...683A.219W} assuming that all Mg and Fe are stored in the dust $(M_{\rm Fe}/M_{\rm Mg})_{\rm elem}=(M_{\rm Fe}/M_{\rm Mg})_{\rm dust}$.

The dust and its opacities can be treated in several ways. The most realistic one is to consider each dust type-size combination as separate with their own density and temperature distributions. It comes, however, at the cost of computational speed. Then it is possible to consider only sizes as separate, with dust types mixed together for each size, or only types, with all sizes mixed together for each type. The crudest option is to mix all of them into a single dust species analogous to~\citet{2025A&A...703A..20K}. We explore these options based on two models and give more details on opacities and impact of metallic iron fraction in Appendix~\ref{app:dustopac}. We choose to go with separate sizes as it gives the same result as separate type-size combinations but twice as fast. In this framework we have three separate dust density distributions: $\rho_s = \rho_{\rm dust}m_s$, where $s$ refers to dust of different size, $\rho_{\rm dust}$ is total dust density summed over all species and $m_s$ is a mass-fraction of species $s$. With adopted composition $m_5 = 0.72$, $m_2=0.21$, $m_{0.1}=0.07$, where indices refer to dust sizes in micron. Initial total dust density is set to $\rho_{\rm dust} = 0.01\rho_{\rm g}$, later to be modified through iterative sublimation procedure. We choose not to introduce any disparity between dust species in their density distributions as the composition was obtained with the same assumption.

After setting up dust density structure, we run RADMC-3D~\citep{2012ascl.soft02015D} for dust temperature calculation ($100\cdot N_r N_\theta N_\varphi$ photons per run, where $N_r N_\theta N_\varphi$ is the total number of cells) together with dust opacities and stellar spectrum and positions.
{The stellar spectra used here are based on the star+accretion models used in \cite{2025A&A...703A..20K}. We kept these models above 0.75$\,\mu$m but substituted the shorter wavelength parts with straight lines fitted in log-log space to the observed UV and optical data points at $<0.75\,\mu$m, including Swift/UVOT\footnote{Ultraviolet/Optical Telescope of Neil Gehrels Swift Observatory} $UVW2$, $UVM2$, $UVW1$, and $U$ points as well as ground-based optical $B$, $g'$, $V$, and $i'$ points \citep{2026A&A...714A.499P}.} To determine the actual positions of two stars, we use a standard two-body problem solution with orbital parameters from~\cite{2016ApJ...818..156C} and stellar masses from~\cite{2023MNRAS.518.5072P}. For a typical model we use $N_r = 200$, $N_\theta=50$ and $N_\varphi = 10$. For higher resolution in the inner disk, 150 points are allocated between $R_{\rm min,grid}$ and 2\,au and the remaining 50 are between 2\,au and 400\,au, both in logarithmic scale. We also tested finer azimuthal resolution $N_\varphi = 50$ and 10 times larger number of photons on a few models and we do not see a significant difference from assumed defaults.

Once dust temperatures are obtained, we start the dust sublimation iteration procedure. For calculating a change in dust density we follow~\citet{2019A&A...630A.147F, 2016ApJ...827..144F}:
\begin{equation}\label{eq:subl}
    f_{s} = 
\begin{cases}
f_{\Delta\tau,s} \left\{ \frac{1-\tanh{\left( \left( \frac{T-T_{s}}{100{\ \rm K}}  \right)^3 \right)}}{2} \right\} \left\{ \frac{1-\tanh{(2/3-\tau_*)}}{2} \right\}, & \text{if } T \geq T_{s}\\
    1, & \text{if } T < T_{s}
\end{cases}
\end{equation}
where $f_{s}$ is a modification factor for dust-to-gas ratio that is limited to 1, $f_{\Delta\tau,s} = 0.2/(\rho_s\kappa_{s,\rm P}(T_*) \Delta r)$, $\tau_* = \int_{R_{\rm min,grid}}^R \alpha_P\,dR$ and $\alpha_P = \sum_s \rho_s\kappa_{s,P}(T_*)$, adjusted for multispecies case. The new dust density is calculated simply as $\rho_{s} = 0.01\rho_{\rm g}m_s\cdot f_{s}$ and $\rho_{\rm g}$ is from Eq.~\ref{eq:gas_dens}. The sublimation temperature $T_{s}$ for all species is a conservative 1500\,K~\citep{2001ApJ...560..957D}. We iterate this calculation until convergence. Our convergence criterion is that number of cells with $\Delta T/T>10\%$ must be below 0.1\% of total number of cells and $\Delta T$ is temperature difference between consecutive iterations. A stricter criterion would be to stop when there are no such points in the grid but our tests have shown that below 0.1\% there is no noticeable change to the SED while convergence itself is achieved faster.

Finally, we give the updated input and $i=27$\textdegree~\citep{2023MNRAS.518.5072P} to RADMC-3D to calculate the SED for comparison with the observations. In either RADMC-3D call we do not include scattering as including it makes a single model two orders of magnitude longer to compute. This is justified as DQ~Tau has a rather low inclination for scattering effects to be important and our tests give only a 2\% difference between absorption-only and anisotropic scattering SEDs. The scattering contribution is instead included in the stellar templates as they were fitted to observations. We also note here that we use gas distribution simply as a reference point for setting the dust densities, and the gas does not play any role in thermal balance or SED computation. On these grounds, we cannot say anything about the actual gas density or temperature distributions in the disk. Table~\ref{tab:sysparam} summarizes adopted input parameters that we keep fixed throughout our modeling.

\begin{table}
    \centering
    \begin{tabular}{l|l|l}
    Parameter & Values & Reference\\\hline
        Stellar masses & 0.587, 0.628\,$M_\odot$ & \citet{2023MNRAS.518.5072P} \\
        Inclination & 27\textdegree & \citet{2023MNRAS.518.5072P} \\
        Distance & 195\,pc & \citet{2021AJ....161..147B} \\
        Period & 15.8 days & \citet{2016ApJ...818..156C} \\
        Eccentricity & 0.568 & \citet{2016ApJ...818..156C} \\
        $A_V$ & 1.42 & {\citet{2025A&A...703A..20K}} \\
        Stellar spectra & --- & {\citet{2025A&A...703A..20K}} \\
        Dust composition & --- & {\citet{2025A&A...703A..20K}} \\
        Disk mass & $79\,M_\oplus$ & {\citet{2024A&A...685A..53G}} \\
        Disk radius & 32\,au & \citet{2019ApJ...882...49L} \\\hline
    \end{tabular}
    \caption{Adopted parameters of the system for modeling input}
    \label{tab:sysparam}
\end{table}

\section{Results}\label{sec:res}

Here we present the results of fitting the mid-infrared emission observed by JWST and reported by~\citet{2025A&A...703A..20K} at four Epochs capturing DQ~Tau in its different states. We first fit JWST Epoch 2 as it represents a quiescent state of the disk with the binary at apastron, and has contemporaneous IRTF observations, so we can fit both together. We use the obtained global structure to then fit the rest of the Epochs by making physically-motivated modifications to that structure and accounting for stellar orbital motion and luminosity variability.

\subsection{Fitting Epoch 2 (quiescence)}\label{subsec:ep2}
 We start our fitting by assuming the simplest parametric structure that is the same for all dust sizes. It has four free parameters: inner radius of the grid $R_{\rm min}$, the exponent of inner disk taper $\gamma_{\rm in}$, aspect ratio $h$, and flaring parameter $\psi$. As the number of parameters is small, we explore the parameter space with a simple equally spaced grid: for $R_{\rm min}$ we go 16 steps from 0.13 to 0.28 au~\citep{2024MNRAS.528.6786P}, for $\gamma_{\rm in}$ 8 steps from -7 to 0, for $h$ 5 steps from 0.03 to 0.07 and for $\psi$ 10 steps from 0.01 to 0.19, resulting in 6400 models in total. After computing synthetic spectra with RADMC-3D on this initial grid, we refine further it using linear interpolation via \texttt{RegularGridInterpolator}\footnote{\url{https://docs.scipy.org/doc/scipy/reference/generated/scipy.interpolate.RegularGridInterpolator.html}}~\citep{2020SciPy-NMeth} to 64 steps for $R_{\rm min}$, 32 steps for $\gamma_{\rm in}$, 20 steps for $h$ and 50 steps for $\psi$, all in the same intervals, resulting in total of 2048000 spectra. We verified the quality of interpolation by computing RADMC-3D spectra at 110 random refined grid points and maximum deviation between the RADMC-3D and interpolation is 2.5\%. At each point of the grid we evaluate a $\chi^2$-like statistic:
\begin{equation}
    S^2 = \sum_\lambda \left(\frac{F_{\rm model} - F_{\rm obs}}{F_{\rm model}}\right)^2
\end{equation}
The sum here goes over the points in the spectrum. We choose this statistic instead of a reduced one (with $\sigma_{\rm obs}$ instead of $F_{\rm model}$ in the denominator) because the formal errors in JWST are so small compared to IRTF ones that IRTF observations end up completely deprioritized in evaluation. The model spectra are scaled to a distance of 195~pc and reddened with an extinction of $A_V=1.42$ mag~\citep{2025A&A...703A..20K}. Extinction is performed with the Python package \texttt{dust\_extinction}~\citep{2024JOSS....9.7023G} using the D03 model~\citep{2003ApJ...598.1017D} and standard $R_V=3.1$.

\begin{figure}[t]
    \centering
    \includegraphics[width=0.5\textwidth]{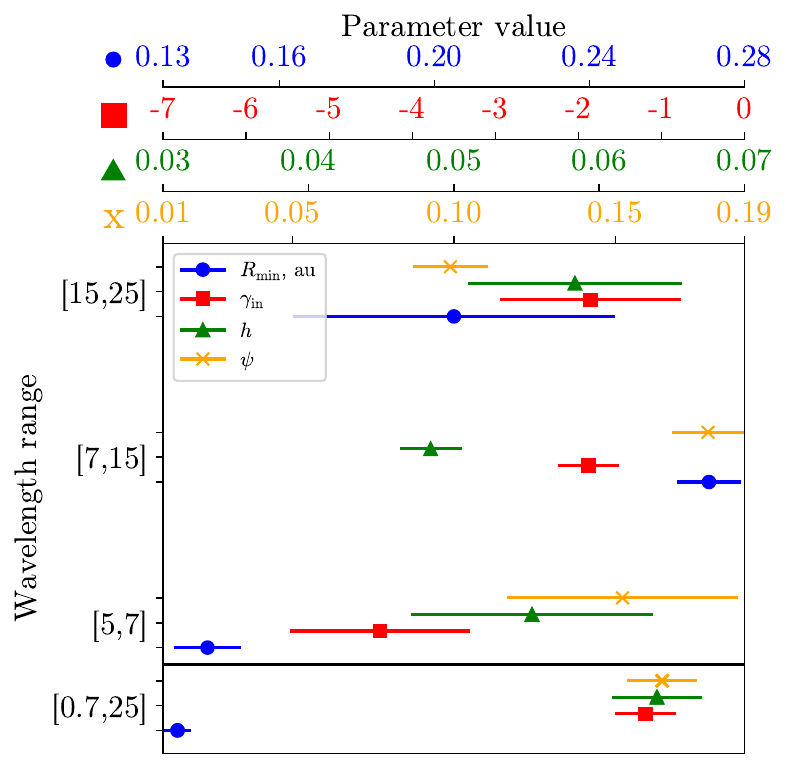}
    \caption{Average parameter values and their standard deviations in the subsamples of the top 500 best fit models based on $S^2$ for the whole (IRTF+JWST) wavelength range and selected wavelengths.}
    \label{fig:chi2_simple}
\end{figure}

\begin{figure}[t]
    \centering
    \includegraphics[width=0.5\textwidth]{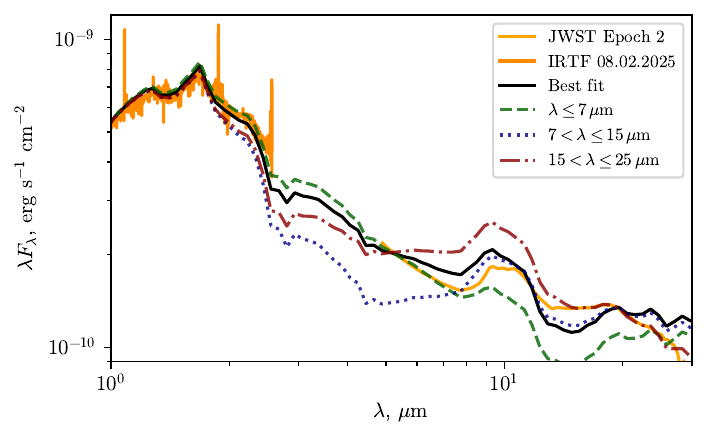}
    \caption{Simple model and observational SEDs of DQ~Tau at Epoch 2. Solid colored lines are observations from JWST (continuum only) and IRTF. Dashed lines and the black line are model SEDs. The black line is the overall best fit model, colored translucent lines are best fits for the corresponding wavelength ranges.}
    \label{fig:fit_simple}
\end{figure}

Figure~\ref{fig:chi2_simple} shows results of our $S^2$ evaluation on a four parameter grid. Based on the global $S^2$ (shown by the points), the observations favor the disk inner rim closer to the stars ($R_{\rm min} < 0.14$\,au), $\gamma_{\rm in}$ close to -1, aspect ratio $h$ around 0.06--0.065, and flaring parameter $\psi$ between 0.15 and 0.19. Globally, the best fit model of the grid has parameter values: $R_{\rm min} = 0.13$\,au, $\gamma_{\rm in} = -0.90$, $h = 0.064$, $\psi = 0.164$. The SED of the best fit model, together with observations, can be seen in Fig.~\ref{fig:fit_simple}.

As can be noticed, the best fit model (solid black curve in Fig.~\ref{fig:fit_simple}) does not fit the observations well. However, if we calculate $S^2$ only in limited wavelength ranges, we can find models that fit those ranges better. They are shown in Fig.~\ref{fig:fit_simple} as well. They differ quite significantly in their parameter values as represented by Fig.~\ref{fig:chi2_simple}. There we see that top models for fitting shorter wavelengths favor lower $R_{\rm min}$ and $\gamma_{\rm in}$ while silicate feature range shows an opposite preference. For longer wavelengths, the preferred $R_{\rm min}$ is more in the middle with a wide uncertainty, a flaring parameter around 0.1, and $\gamma_{\rm in}$ similar to the silicate feature range. The aspect ratio for all individual ranges lies around 0.05-0.06.

Analyzing individual models further, we find that the preference for higher $\gamma_{\rm in}$ and $R_{\rm min}$ in the silicate feature range is misleading: although the fits are better, they are still far from the observations, with the feature being too strong. In fact, we do not find a suitable fit for the feature in the whole grid: lower $\gamma_{\rm in}$ leads to a sharp temperature change over region where the feature is emitted, raising the flux of the shorter wavelength end of the feature over the longer one. The higher $\gamma_{\rm in}$ makes the feature too strong before ends of the feature sit on the same level as in observations. Only at $R_{\rm min} > 0.2\,$au high $\gamma_{\rm in}$ allows the feature's ends to even out, which explains the preference for both parameters being high in the top fit models. The feature still remains too strong at those values but its tip can fit the observations well. The longer wavelength part, however, wants to be cooler as can be seen from the lower flaring parameter. At these radii the impact of $R_{\rm min}$ and $\gamma_{\rm in}$ is less and can be compensated by a change in the aspect ratio, hence the much wider uncertainties.

 Interestingly, if we limit ourselves to $R_{\rm min}$ and $\gamma_{\rm in}$ values that fit shorter wavelengths best, we find that we can fit smaller parts of the silicate feature by changing the flaring parameter only. To stitch a fit for the whole silicate feature, we have to vary $\psi$ within $\Delta \psi = 0.1$, with each model fitting a $\Delta \lambda \approx 1\,\mu$m range. This suggests a rapid change in flaring in the region which the silicate feature is mainly emitted from. Then the next natural description of the vertical structure is to introduce a variable flaring parameter that changes from one value at the inner rim to a second one marking the beginning of the ``outer'' disk:
\begin{equation}\label{eq:varflar}
    \psi(R) = 
\begin{cases}
\psi_{\rm in} + (\psi_{\rm out} - \psi_{\rm in}) \left( \frac{R - R_{\rm min}}{R_{\rm out} - R_{\rm min}} \right)^{p_\psi}, & \text{if } R<R_{\rm out}\\
    \psi_{\rm out}, & \text{if } R \geq R_{\rm out}
\end{cases}
\end{equation}
Here we introduce four new parameters: flaring parameter at the inner rim $\psi_{\rm in}$, flaring parameter of the outer disk $\psi_{\rm out}$ (replaces $\psi$), inner radius of outer disk $R_{\rm out}$ and gradient of flaring parameter radial dependence $p_\psi$. Using insights from the simple structure fitting, we manually explored values of $R_{\rm min}$ around 0.13--0.14\,au, $\gamma_{\rm in}$ around $-6$ and $-4$, $h$ around 0.05--0.06, $\psi_{\rm out}$ around 0.01--0.1, and $\psi_{\rm in}$ around 0.1--0.2. For completely new parameters $R_{\rm out}$ and $p_\psi$, we explored wider ranges of 0.3--2\,au and 0.5--10, respectively. 

\begin{figure*}[t]
    \sidecaption
    \includegraphics[width=12cm]{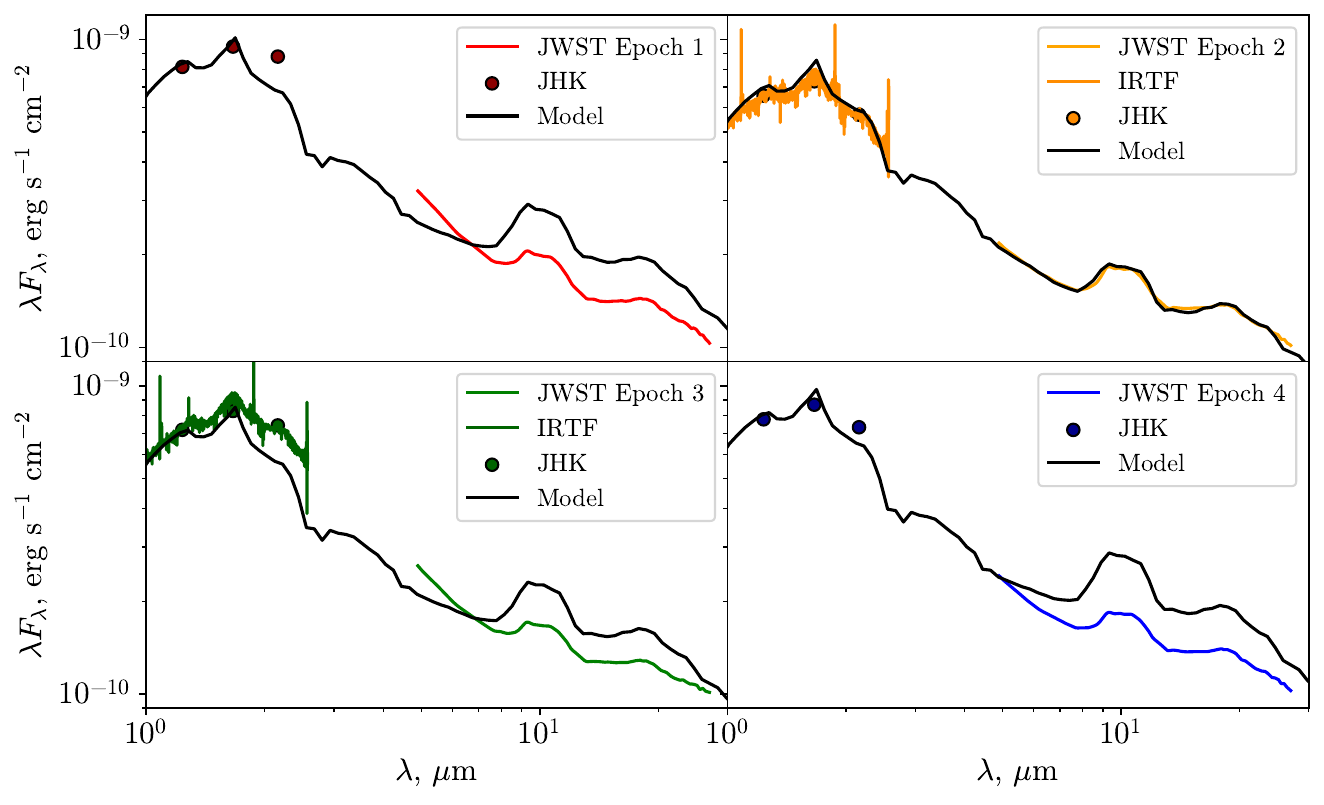}
    \caption{Model and observational SEDs of DQ~Tau at four Epochs. Solid colored lines are observations from JWST (continuum only) and IRTF. Colored points are JHK photometry points. Solid black lines are model fits and for Epoch 2 it is the best fit model with variable flaring parameter. For all models the same disk structure is used with parameters: $R_{\rm min} = 0.13\,$au, $\gamma_{\rm in} = -5$, $h = 0.053$, $\psi_{\rm in} = 0.15$, $\psi_{\rm out} = 0.05$, $R_{\rm out} = 0.93\,$au and $p_\psi = 3$. The only difference between models is stellar positions and input spectra.}
    \label{fig:fit_varflar}
\end{figure*}

With this approach we find a close fit for Epoch 2, shown in the right upper panel of Fig.~\ref{fig:fit_varflar}. The final best fit parameter set: $R_{\rm min} = 0.13\,$au, $\gamma_{\rm in} = -5$, $h = 0.053$, $\psi_{\rm in} = 0.15$, $\psi_{\rm out} = 0.05$, $R_{\rm out} = 0.93\,$au and $p_\psi = 3$. These values, except for $R_{\rm min}$, will be used for fitting other Epochs. 

We note here that these fit values are not absolutely unique solutions. They depend on the inputs, which are also uncertain, and five out of seven parameters effectively define one variable, scale height, which naturally introduces some degeneracy and correlations between parameters. We explore the effects of the individual parameters on the SED in Appendix~\ref{app:params}. It is not a goal of this work to find particular parameters of the vertical structure of DQ~Tau's inner disk. The purpose of this section is to establish a well-fitting baseline model, which we will introduce variations to, to fit the other Epochs, gaining insights into the inner disk dynamics. The most robust conclusion that we can make here about DQ~Tau vertical structure in quiescence is that its inner disk ($\lesssim1\,$au) is heavily flared and lacks a puffed up inner rim, while the outer disk ($\gtrsim1\,$au) is shadowed, possibly due to dust settling. Additionally, our modeling predicts a quiescent rim rather close to the stars ($\approx$0.13-0.16\,au), contrary to estimates of~\citet{2019ApJ...877...29M} and~\citet{2025A&A...703A..20K}. 

\subsection{Fitting the other Epochs}

First, we test the scenario of no dynamical changes in the disk, only changing the stars' positions and luminosities. Figure~\ref{fig:fit_varflar} shows SEDs under these assumptions besides the best fit model for Epoch 2. For all Epochs we overestimate the emission at wavelengths $>8\,\mu$m and obtain too strong silicate features. For Epochs 1 and 3, however, we also get a strong lack of flux at $<8\,\mu$m, while for Epoch 4 emission is too strong for the entire mid-IR wavelength regime. This result signifies that something beyond the stellar changes must occur in the system, most likely the structural changes in the disk. As there are only 6 days between Epoch 2 and 3, we choose to leave structure obtained for Epoch 2 unchanged and make changes only within the 0.08-0.13 au region. 

Starting with Epoch 1, we fit by simply adding a dust ring to this new region while parametrically controlling its vertical position $z_{\rm ring}$, its vertical width through flaring parameter $\psi_{\rm ring}$ and the amount of dust through parameters $A_{\rm ring}$ and $A_{\rm edge}$. The flaring parameter inside the ring $\psi(R_{\rm min}<R<R_{\rm min,2})$ changes similarly according to the top Eq.~\ref{eq:varflar}: 
\begin{equation}
    \psi(R_{\rm min}<R<R_{\rm min,2}) = \psi_{\rm ring} + (\psi_{\rm in} - \psi_{\rm ring}) \left( \frac{R - R_{\rm min}}{R_{\rm min,2} - R_{\rm min}} \right)^{p_\psi},
\end{equation}
where $R_{\rm min,2} = 0.13\,$au is the inner rim radius at Epoch 2. The amount of dust is controlled similarly to Eq.~30 and 31 of \citet{2018ApJ...869L..46D}:
\begin{equation}
\begin{split}
    \Sigma_g (R) = \Sigma_{g0}(R) &\times \exp{\left[-A_{\rm ring} \exp{\left( \frac{-(R-R_{\rm ring})^2}{2w_{\rm ring}^2} \right)}\right]}\times \\ &\times\exp{\left[- A_{\rm edge} \exp{\left( \frac{-(R-R_{\rm edge})^2}{2w_{\rm edge}^2} \right)} \right]},
\end{split}
\end{equation}

where $\Sigma_{g0}(R)$ follows Eq.~\ref{eq:sigmag} and $R_{\rm ring} = 0.12\,$au and $w_{\rm ring} = 0.02\,$au, $R_{\rm edge} = 0.08\,$au and $w_{\rm edge} = 0.01\,$au. We fix the $r_{\rm ring}$ and $w_{\rm ring}$ to affect both the new inner dust and to smooth the 0.13\,au edge to resemble how it looked at Epoch 2. The $R_{\rm edge}$ and $w_{\rm edge}$ were chosen to target specifically the very edge of the dust ring, and hence the near-IR contribution. We explore a wide range of these parameters: $R_{\rm min}$ from 0.08 to 0.11, $z_{\rm ring}/R$ from 0 to 0.3, $\psi_{\rm ring}$ from 0.05 to 0.5 and $A_{\rm ring}$ and $A_{\rm edge}$ from 0 to 20. Plots reflecting the impact of each individual parameter can be found in Appendix~\ref{app:params}. It should be noted here that as we assume mirror symmetry with respect to the midplane the ring is effectively doubled with one ring above and one below the midplane.

\begin{figure*}[t]
    \sidecaption
    \includegraphics[width=12cm]{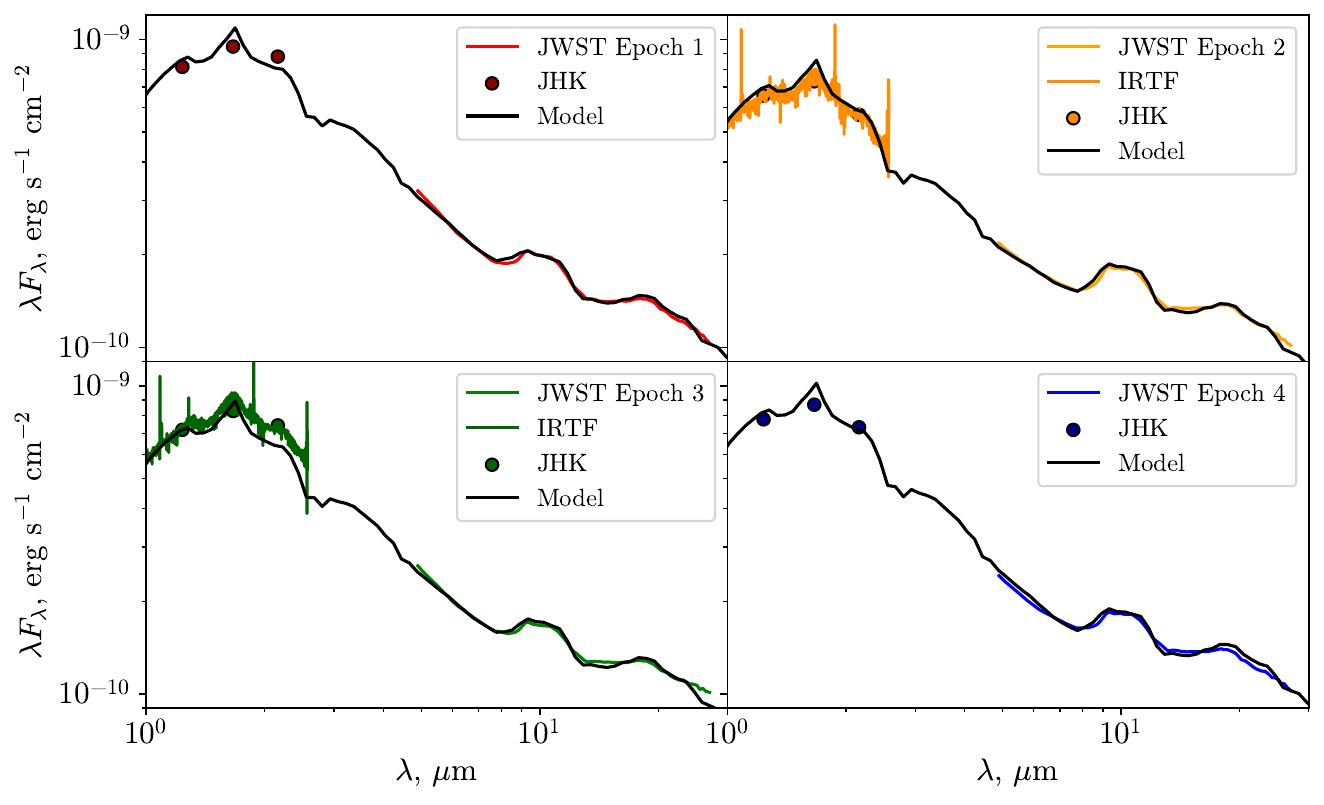}
    \caption{Same as Fig.~\ref{fig:fit_varflar} but with best fit models.}
    \label{fig:bestfits}
\end{figure*}

Top left panel of Fig.~\ref{fig:bestfits} demonstrates the best fit model for Epoch 1, with parameter values: $R_{\rm min} = 0.08\,$au, $z_{\rm ring}/R = 0.11$, $\psi_{\rm ring} = 0.3$, $A_{\rm ring} = 9$, and $A_{\rm edge} = 6$, the rest being kept as for Epoch 2. Notably, this best fit ring is hollowed out in the midplane and has an overall surface density four orders of magnitude lower. The unoccupied midplane allows us to keep emission from the hottest part of the previous inner rim at 0.13\,au while adding the new contribution from the ring. Additionally, the dust at $z/R \approx 0.1$ provides the needed shadowing of the flared region of the disk that produces mid-IR emission.

\begin{figure}
    \centering
    \includegraphics[width=0.5\textwidth]{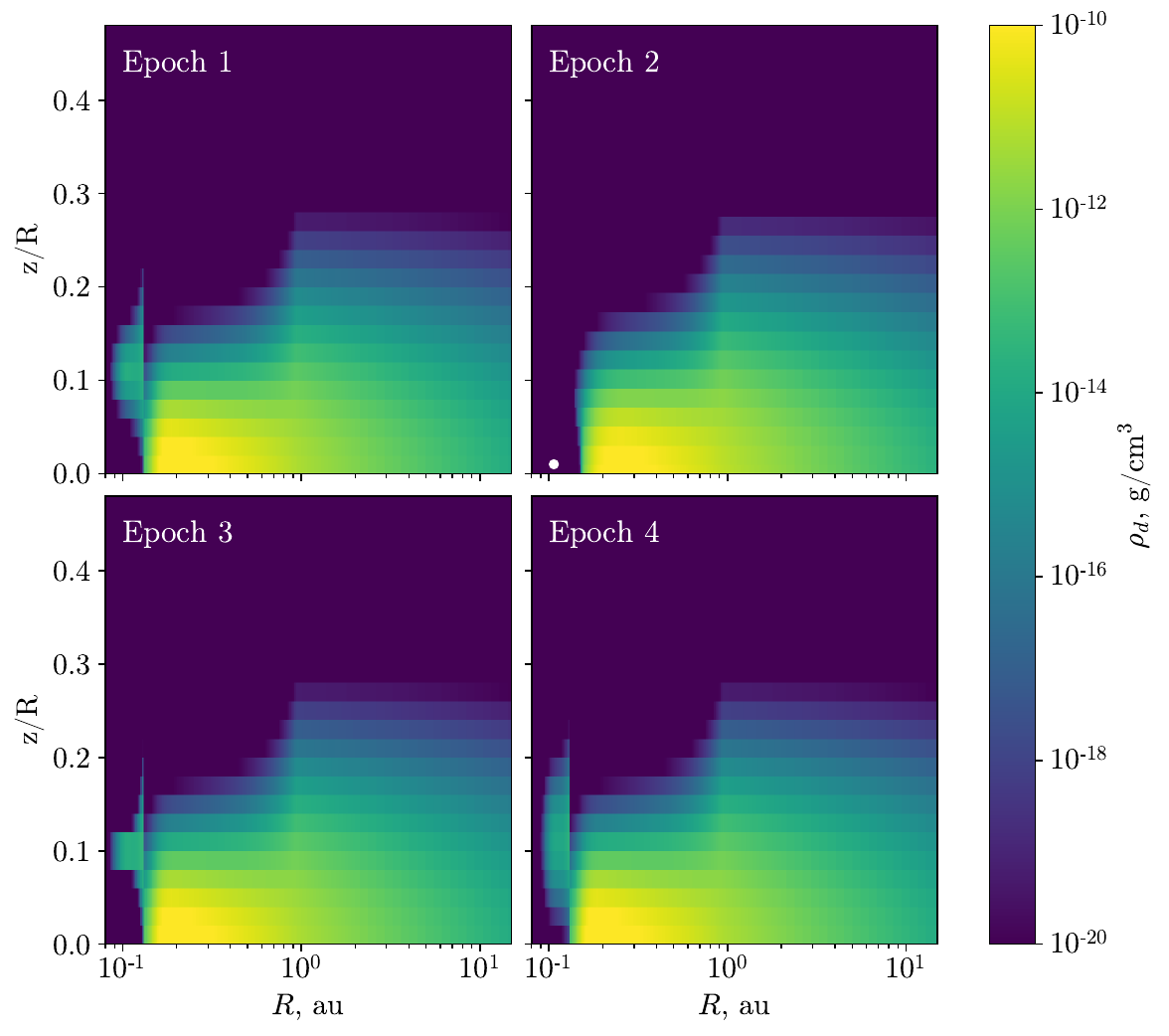}
    \caption{Density distributions of 5\,$\mu$m dust species along the direction of the major axis for best fit models for all four Epochs. The white dot in the upper right panel represents the approximate position and radial size of the star closer to the disk at Epoch 2 (in the models stars are directly in the midplane but here we slightly elevated the point for visual purposes).}
    \label{fig:vdistro}
\end{figure}

As Epochs 3 and 4 are almost at the same orbital phase as Epoch 1, we first tried the same structure. For Epoch 3, it gives too much shadowing of the disk. What was required to change for the fit is reducing $z_{\rm ring}/R$ to 0.1 and narrowing the ring with higher $\psi_{\rm ring} = 0.5$, while slightly increasing the amount of matter by setting $A_{\rm ring} = 8.5$ and $A_{\rm edge} = 5$. Overall, Epoch 3 required a narrower and denser clump of dust. For Epoch 4, Epoch 1 parameters give a near perfect fit for $\lambda > 9\,\mu$m but an overabundance of flux at shorter wavelengths. To remedy that we decrease $\psi_{\rm ring}$ to 0.2 and increase $A_{\rm edge}$ to 15. Such a drastic increase in $A_{\rm edge}$ is equivalent to changing $R_{\rm min}$ to $\approx$0.09\,au. As Epoch 4 is at a later phase than Epoch 1 and 3, it makes sense that the innermost edge of the ring is more depleted. Best fits for both Epochs are illustrated in the lower panels of Fig.~\ref{fig:bestfits}. We note that for Epochs 1 and 3 we do not fit the K-band well, which may hint at more complex processes happening beyond the dust sublimation limit, which we do not model here. Summarizing, all periastron Epochs can be fitted by adding a low-density hollowed out dust ring between the periastron and apastron stellar positions. Fig.~\ref{fig:vdistro} shows the dust density distributions along the major axis for the resulting best fit models. For all Epochs the azimuthal distribution is slightly asymmetric due to sublimation. In case of Epochs 1, 3 and 4 it gradually clears out the ring inner rim up to 0.1\,au within a 40\textdegree\ cone centered around the stars. The case of Epoch 2, on the side of the star that is closer to the disk, can be seen in Fig.~\ref{fig:vdistro}.

\section{{Discussion}}
\label{sec:discussion}

\subsection{Thermal and dynamic timescales}

The main limitation of our models is that they are static snapshots with temperatures obtained by a static radiative transfer code while DQ~Tau is a system that varies on relatively short timescales. The orbital period of the DQ~Tau binary is 15.8 days, but its pulsed brightenings occur on even shorter timescales of $\approx$4 days~\citep{2025A&A...703A..20K}. A good estimate of dynamical timescale is the local Keplerian  timescale $t_{\rm dyn} = 1/\Omega_{\rm K} = \sqrt{R^3/GM_*}$. Taking $M_* = M_{1,*} + M_{2,*} = 1.2\,M_\odot$ \citep{2023MNRAS.518.5072P}, $t_{\rm dyn} = 4$ days corresponds to $R=0.18\,$au. Given that all our structural changes are within 0.13\,au ($t_{\rm dyn}=2.5$ days), they are well justified. In Fig.~\ref{fig:hydro} we show three epochs of a hydrodynamical simulation of DQ~Tau (more details in Section~\ref{sec:hydro}) and there we can also see that in 6 days the interior of 0.3\,au changes significantly. Notably this time is enough for a streamer to develop and almost reach one of the stars. 

The characteristic heating and cooling timescales of the disk midplane can be estimated as \citep{2025A&A...700L..24L}:
\begin{equation}
    \tau_{\rm heat}= \frac{c_V T}{2 \kappa_{\rm P} F}\left(1 + 2\tau_{\rm P} + \frac{3}{2}\tau_{\rm P}\tau_{\rm R}\right),\label{eq:tau_h}
\end{equation}
\begin{equation}
    \tau_{\rm cool}= \frac{c_V}{4 \kappa_{\rm P}  \sigma_{\rm SB} T^3}\left(1 + 2\tau_{\rm P} + \frac{3}{2}\tau_{\rm P}\tau_{\rm R}\right),\label{eq:tau_c}
\end{equation}
where $c_V=k_{\rm B}/(\mu m_{\rm amu}(\gamma_{\rm gas}-1))$ is the specific gas heat capacity, $\tau_{\rm P/R}$ are the Planck/Rosseland mean optical depths to the disk midplane, $\kappa_{\rm P}$ is the Planck mean opacity (per gram of gas), $F = \varphi L/4\pi R^2 $ is the irradiation flux at radial distance $R$, $\varphi$ is the grazing angle, and $T$ is the disk midplane temperature. 

\begin{figure}
    \centering
    \includegraphics[width=0.5\textwidth]{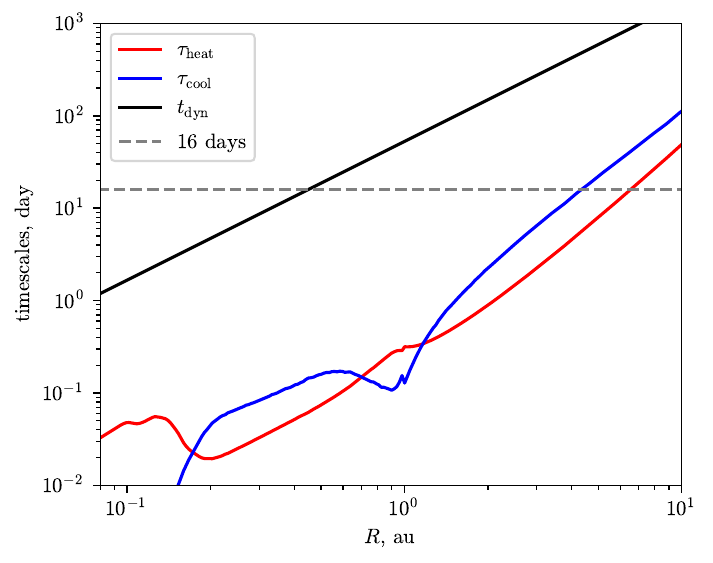}
    \caption{Dynamical, heating, and cooling timescales for disk at optical depths to thermal radiation $\tau_{\rm P}=1$.}
    \label{fig:coolheat}
\end{figure}

The timescales in Eqs. \ref{eq:tau_h}--\ref{eq:tau_c} characterize the thermal response of the disk midplane. For the fitting procedure presented in this work, the important factor is the response of the disk upper regions, where the $\approx10\,\mu$m emission originates. Assuming $\tau_{\rm P}\approx\tau_{\rm R}\approx1$ for this region, we can roughly estimate the validity of the static radiation transfer to model disk emission in the near-/mid-IR wavelength range.
We assume $\varphi=0.05, \gamma_{\rm gas} = 5/3, \mu = 2.3, L = 1.87 \,L_{\odot}$~\citep{2023MNRAS.518.5072P}, $T$ is dust surface-weighted average of dust temperatures ($T_{\rm gas}$ in the static approach) taken at local $\tau_{\rm MIR}=1$ surface at Epoch 1, and $\kappa_{\rm P}$ is calculated as the dust mass-weighted average of Planck mean opacities at that temperature. With these assumptions the emitting regions in the inner disk adapt to variable irradiation on timescales shorter than a day (see Figure~\ref{fig:coolheat}). As shown by~\citet{2024A&A...683A.219W} in their Fig. 12, most of the radiation in the near- to mid-IR range comes from the $\lesssim4$\,au region, so the static RT assumption marginally holds, but this aspect requires further study.

\subsection{Comparison with hydrodynamical simulations and uniqueness of the solution}\label{sec:hydro}

\begin{figure*}[t]
    \centering
    \includegraphics[width=\textwidth]{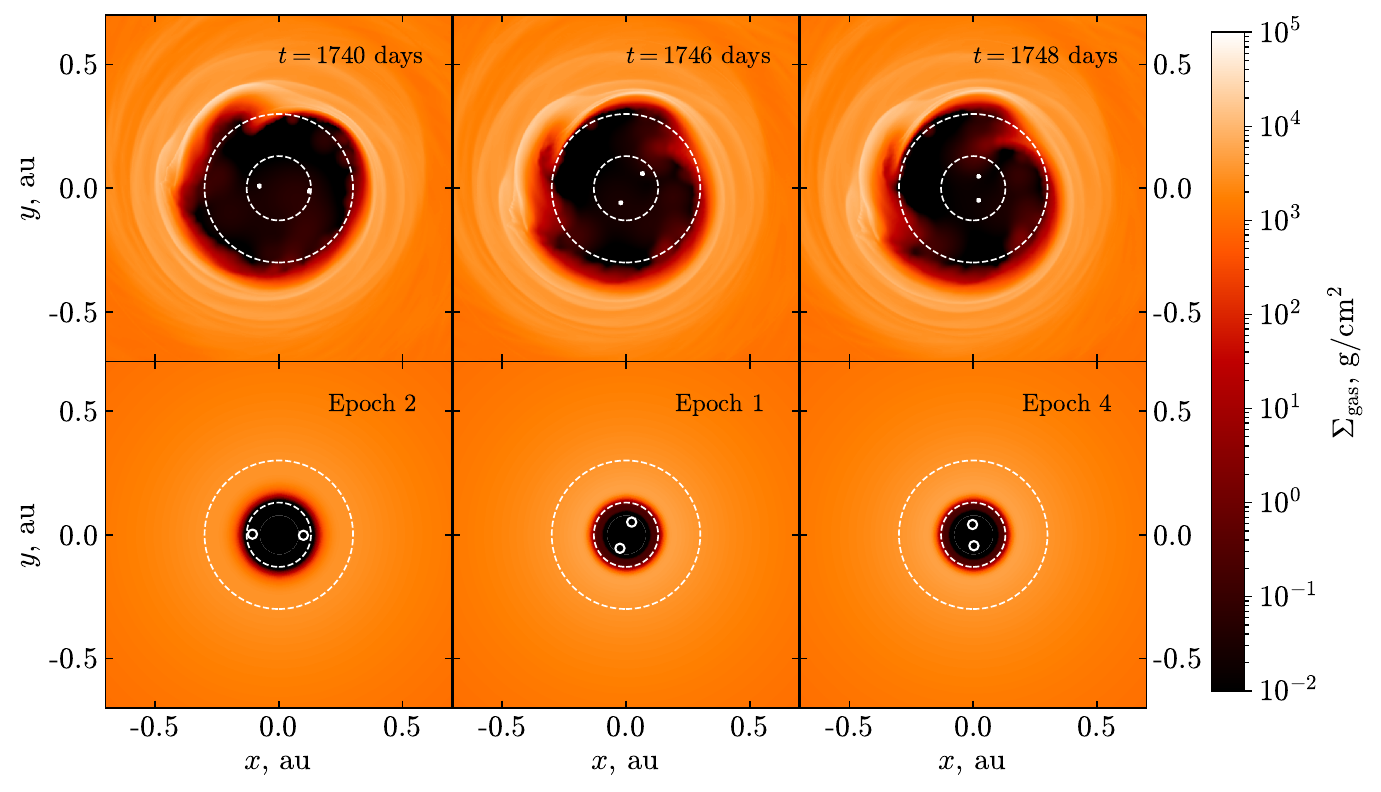}
    \caption{Top panel: surface density distributions from Phantom simulation of DQ~Tau at three time moments corresponding to observational Epochs: left is Epoch 2, center is Epoch 1
    and right is Epoch 4. Made with SPLASH~\citep{2007PASA...24..159P}. Bottom panel: same surface density distribution but for our best fit models of the same Epochs. Dashed circular lines for all plots give locations of 0.13 and 0.3\,au from the center.}
    \label{fig:hydro}
\end{figure*}

To test our dynamical predictions from radiative transfer, we run our own hydrodynamical simulations with Phantom~\citep{2018PASA...35...31P} using \texttt{disc} setup. All the binary and disk parameters are the same as adopted in Section~\ref{sec:model}, except for the inner radius, which we set to 0.2\,au here. We run the model for 100 orbits to bring the system to a stable state and then 11 more orbits with Adaptive Particle Refinement~\citep{2025PASA...42...16N} for finer resolution. The top panel of Fig.~\ref{fig:hydro} shows column density distributions at three time moments of the last orbit of the simulation corresponding to observational Epochs 2, 1 and 4. There, we see that the binary dynamically clears out a cavity around it with an inner radius of 0.3\,au, in agreement with simulations of~\citet{2002A&A...387..550G}. The cavity is not completely devoid of matter but hosts gas with a density five to six orders of magnitude lower than at the cavity rim. The rim itself is asymmetric with a higher density region that precesses around the cavity over approximately six binary periods and is created by discarded streamers after their encounter with the binary. Interestingly, during most of the orbits we see only one streamer captured by the lower mass companion that, however, gets closer to the disk rim. The streamers themselves can be denser and more defined similar to~\citet{2002A&A...387..550G} or more diffuse as seen in Fig.~\ref{fig:hydro}. None of the streamers feed the stars directly and instead they have close encounters with the binary and are sent to the opposite side of the cavity. In principle, such a streamer could be equivalent in flux to our dust ring we introduced to fit Epochs 1, 3 and 4. 

\begin{figure}[t]
    \centering
    \includegraphics[width=0.5\textwidth]{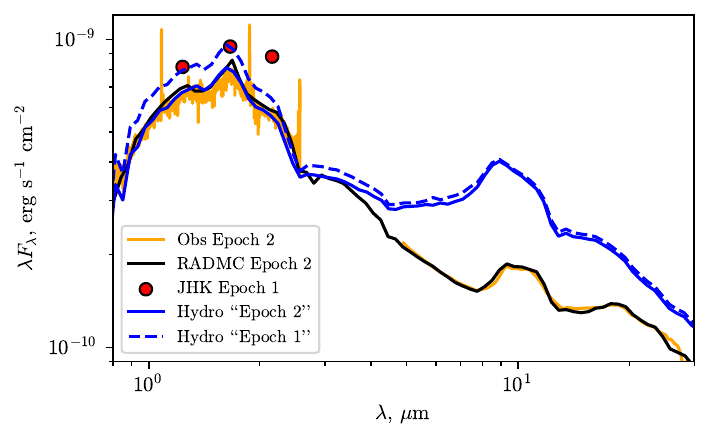}
    \caption{Observational and model SEDs of DQ~Tau at two Epochs. Observational data are the same as in Fig.~\ref{fig:bestfits}, ``RADMC Epoch 2'' is our best fit model for Epoch 2, ``hydro'' refers to SEDs computed with MCFOST based on time moments from Phantom simulation.}
    \label{fig:hydrosed}
\end{figure}

In the bottom panel of Fig.~\ref{fig:hydro} we show surface density distributions of our best fit models for the same corresponding Epochs. The main discrepancy lies between 0.13 and 0.3\,au where the hydrodynamic model predicts a cavity and we do not. The inside of 0.13\,au, especially the dust ring, is in agreement in surface density. The natural question is then whether the low-density 0.3\,au cavity can fit the observations as well. 
To check that, we run MCFOST~\citep{2006A&A...459..797P, 2009A&A...498..967P} directly on Phantom results with the same dust properties as supplied to RADMC-3D. For stellar properties we use the flag \texttt{-age 1Myr}. The resulting SEDs for Phantom time moments on the left and middle upper panels of Fig.~\ref{fig:hydro} (further on called ``Epoch 2'' and ``Epoch 1'', respectively) can be found in Fig.~\ref{fig:hydrosed} together with observational SEDs. The stellar templates for both time moments are slightly brighter than in the observations due to a possible mismatch of stellar radii from the isochrones and radii of the actual stars. As a change in stellar luminosity is known to scale the disk emission self-similarly~\citep{1997ApJ...490..368C}, we scaled the whole SED by 0.7 for ``Epoch 2'' and by 0.8 for ``Epoch 1'' to fit the stellar templates used for RADMC-3D. As can be seen, HD+RT predicts a much brighter disk than in observations and a different silicate feature shape but a similarly shadowed outer disk. Additionally, these models predict no change in the infrared part of the disk SED.

Such stark difference in the mid-IR between Phantom and our parametric model is the direct consequence of a change in the position and structure of the inner rim. On our grid of simple parametric models (Section~\ref{subsec:ep2}) we have seen similarly bright mid-IR emission from disks with $R_{\rm min} \approx 0.28\,$au and $\gamma_{\rm in}=-1,0$, which is explained by inner rim being colder and at the same time bigger. That also explains why mid-IR does not change for Phantom ``Epoch 1'' despite the brightening of the stars: moving inward diffuse streamers are shadowing the rim. In our simple models, however, such distant rim is accompanied by an equally strong reduction in the near-IR flux down to the stellar template, while Phantom has near-IR at roughly the same level as our parametric best fit. The reason here is the contribution from diffuse particles inside the cavity, which are absent in our simple models. We note, however, that a low resolution in particle density is known to cause problems and artifacts when particles are put onto a grid~\citep{2021MNRAS.500.5268I, 2022A&A...665A..25C}. MCFOST has a safeguard against such cases~\citep{2019MNRAS.484.4951N}, yet 2-4\,$\mu$m flux may still be overestimated. Regardless, it is clear that we can distinguish between these cavities spectroscopically with radiative and hydrodynamic predictions being at strong odds.

\begin{figure}[t]
    \centering
    \includegraphics[width=0.5\textwidth]{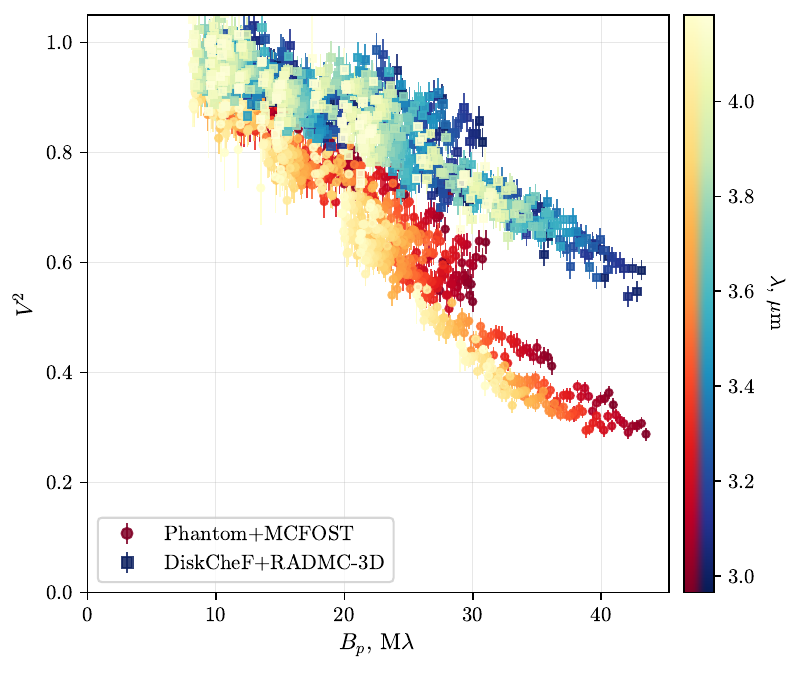}
    \caption{Simulated squared interferometric visibility ($V^2$) as a function of projected baseline ($B_p$), expressed in millions of observing wavelengths (M$\lambda$), for two models of DQ~Tau at Epoch 2: our parametric model (squares) and hydrodynamical model (circles). The squared visibility measures how spatially resolved the infrared emission is, with ($V^2=1$) corresponding to an unresolved source.}
    \label{fig:viscomp}
\end{figure}

A different independent way of constraining the inner disk can be obtaining data from high spatial resolution instruments, in particular infrared interferometers, like MATISSE\footnote{Multi-AperTure mid-Infrared SpectroScopic Experiment}. To test that, we produced synthetic multiwavelength images in $LM$ and $N$ of best fit Epoch 2 with RADMC-3D and scaled Phantom ``Epoch 2'' with MCFOST. This images were then processed by ASPRO2~\citep{2013ascl.soft10005B} to simulate observations by MATISSE full configuration (all four UTs) and obtain visibilities. The results for $LM$ band can be seen in Fig.~\ref{fig:viscomp}. For the $N$ band the source was too dim for both models and visibilities could not be confidently retrieved. For the $LM$ band, however, we see that the two models are easily distinguishable with MATISSE's capabilities. Future possible observations from instruments like MATISSE would be of great help in further constraining the inner dynamics of DQ~Tau.
 
Lastly, we would like to note that the problem of this paper is inherently degenerate as the spectrum is the result of integration over the area we are trying to reconstruct. Throughout Section~\ref{sec:res} we adopted the approach of simplest models while taking into account physical constraints and continuity. We do not and we cannot claim that the found best fit density structures are the actual ones for DQ~Tau. The best takeaway here is that explaining the mid-IR changes between DQ~Tau's Epochs requires an inward movement of hot dust of variable shape in a way that shadows the disk. This finding is in agreement with the hypothesis of \citet{2025A&A...703A..20K}. The actual spatial distribution is most likely azimuthally asymmetric with dust in the shape of streamers or clumps in line with the predictions of hydrodynamic models, while the actual vertical extent of this dust may resemble more a localized disk warp.

\section{Conclusions}\label{sec:concl}

In this work, we fitted the mid-infrared emission of four observational epochs of DQ~Tau. Using radiative transfer code RADMC-3D, we explored simple parametric models varying vertical structure and inner rim position, introducing more complexity if needed. Our findings can be summarized as follows:
\begin{enumerate}
    \item The best fit of the whole disk for the quiescent epoch suggests that the inner disk ($\lesssim1\,$au) is heavily flared, while the outer disk ($\gtrsim1\,$au) is shadowed.
    \item Our best fit models suggest an inner rim very close to the stars ($\approx$0.13-0.15\,au), while hydrodynamical simulations predict an inner cavity of $\approx$0.3\,au. The simulated SED of hydrodynamic models strongly overpredicts the mid-IR flux directly due to inner rim position. Overall, we find here an apparent difference between radiative and hydrodynamical predictions. We recommend high resolution infrared interferometry as a third independent constraint on the inner rim structure.
    \item The difference between quiescent and bursting epochs of DQ~Tau is explained by an inward movement of hot dust in a way that shadows the rest of the disk.
    \item The differences between bursting epochs of DQ~Tau are explained by the variable shape of the inward moving dust clumps and the amount of matter in them.
\end{enumerate}

\begin{acknowledgements}
      We are thankful to the anonymous referee for their constructive comments and suggestions that helped to improve the manuscript.
      The authors thank C. Dullemond, Th. Henning, J. Varga, and M. Flock for valuable discussions and advice on radiative transfer and treatment of dust in modeling. The authors thank D. Price for valuable discussions and introduction to the hydrodynamical modeling. L. Zwicky thanks T. Molyarova for mentoring and emotional support.
      L. Zwicky, P. \'Abrah\'am, and \'A. K\'osp\'al acknowledge financial support from the Hungarian NKFIH OTKA project no. K-147380. The research leading to these results has received funding from the European Union’s Horizon 2020 research and innovation programme under Grant Agreement 101004719 (ORP). This work was also supported by the NKFIH NKKP grant ADVANCED 149943, which has been implemented with the support provided by the Ministry of Culture and Innovation of Hungary from the National Research, Development and Innovation Fund, financed under the NKKP ADVANCED funding scheme. This publication is based upon work from COST Action PLANETS CA22133, supported by COST (European Cooperation in Science and Technology). VA is supported by the RSF grant 26-12-00349.
    
\end{acknowledgements}

\bibliographystyle{aa} 
\bibliography{References}

\begin{appendix}
\nolinenumbers
\section{Dust treatment}\label{app:dustopac}
\begin{figure*}[h]
    \sidecaption
    \includegraphics[width=12cm]{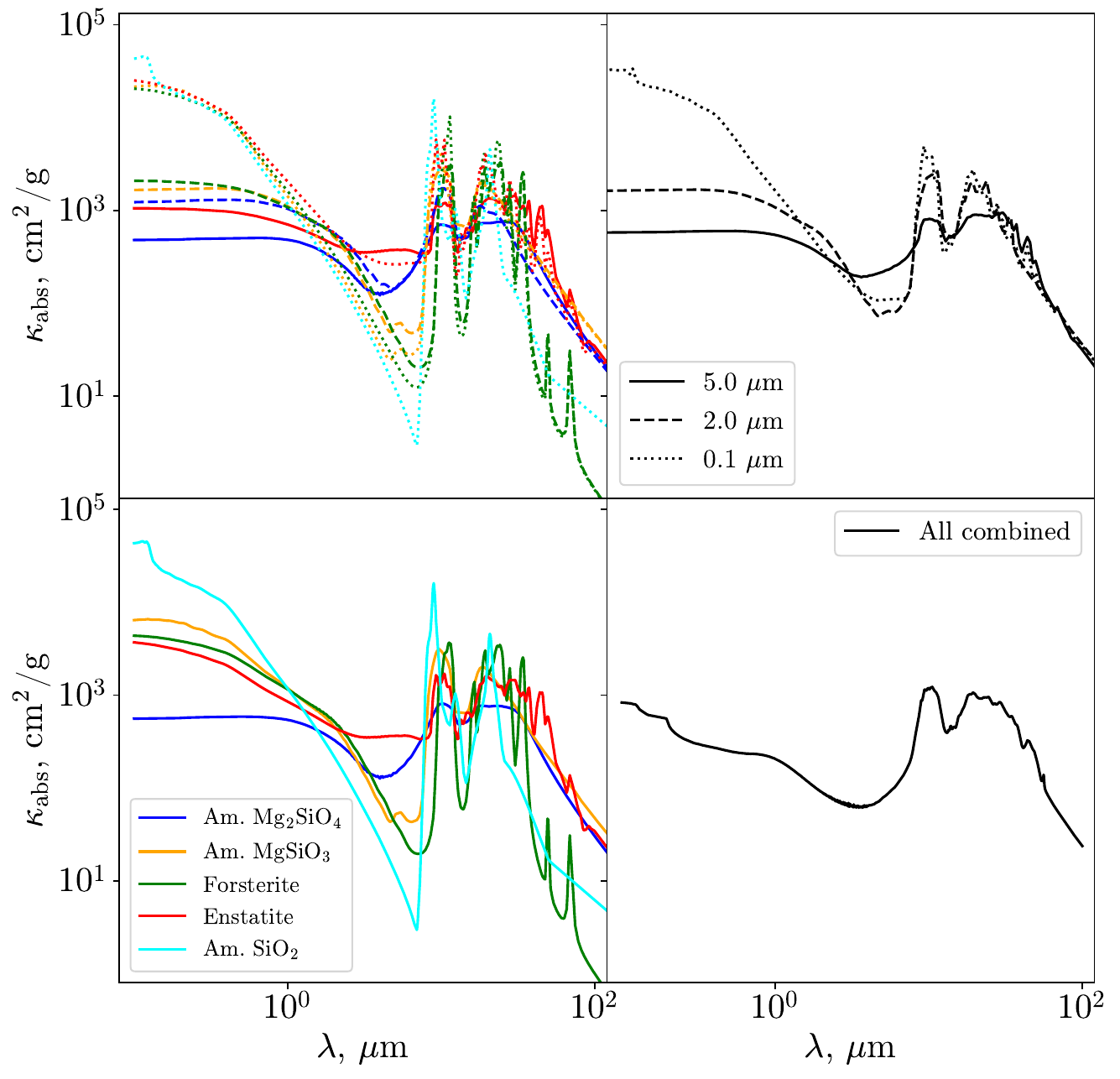}
    \caption{Opacity curves of used dust components under different approaches. Upper left: each dust type and size combination is separate. Upper right: each size is separate. Left lower: each type is separate. Right lower: all types and sizes combined together}
    \label{fig:opac}
\end{figure*}

Figure~\ref{fig:opac} shows opacity curves of dust types and sizes under different approaches used in this work. Used mass fractions are presented in Table B.2 in~\citet{2025A&A...703A..20K}. Opacity curves in Fig.~\ref{fig:opac} were generated with mass fractions for Epoch 2 but as there is little variation in fractions between epochs, opacity curves are valid for all of them. Each opacity curve has iron mixed in with an 11\% mass fraction. Mixing of iron into individual dust types and mixing of iron and dust types into optical constants for each size are performed using \texttt{optool}. Mixing of all types and sizes into one is done as a weighted with mass fraction average of ready opacity curves for each type and size. Mixing of all sizes for each type is done through weighted averaging as well.

\begin{figure}[h]
    \centering
    \includegraphics[width=\columnwidth]{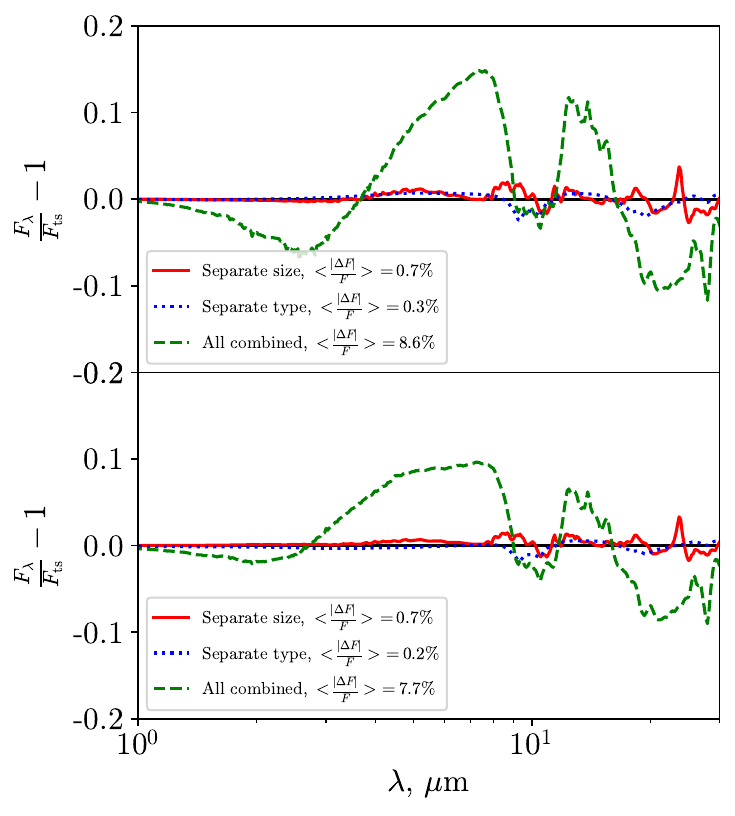}
    \caption{The deviation of model SEDs with different treatment of dust from the model where each dust component is treated as separate. Top panel: model with $R_{\rm min} = 0.13$\,au, $\gamma_{\rm in} = -1$, $h = 0.06$, $\psi=0.18$. Bottom panel: model with $R_{\rm min} = 0.13$\,au, $\gamma_{\rm in} = -5$, $h = 0.06$, $\psi=0.1$}
    \label{fig:dust_sed_comp}
\end{figure}

We test these four approaches on two models with the simplest parametric structure. 
Deviations of the SEDs of all approaches relative to the separate type-size approach for two models are shown in Fig.~\ref{fig:dust_sed_comp}. For both models we see that both the separate size and separate type approaches are very close to the separate type-size, with an average deviation below 1\%. The separate type approach has a slight ($\lesssim$5\%) systematic deviation around silicate features (10 and 18\,$\mu$m), while for the separate size approach the largest deviations arise from minor chaotic subfeature differences in the opacity curves beyond 8 $\mu$m. The approach of a single dust population that uses the same opacity curve as in~\citet{2025A&A...703A..20K} (except for 11\% of Fe), however, significantly differs, misshaping the silicate feature and giving up to 15\% more emission in the near-IR. Based on these results, we choose to use the separate size approach for the rest of the work.

\begin{figure}[h]
    \centering
    \includegraphics[width=\columnwidth]{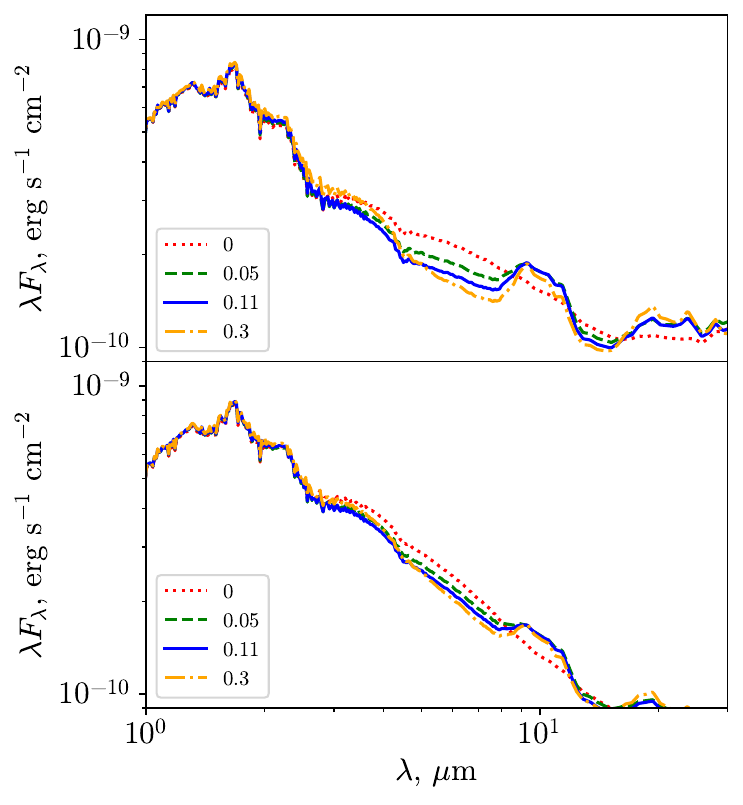}
    \caption{Model SEDs with different metallic iron fractions. Same models in the same order are used as in Fig.~\ref{fig:dust_sed_comp}}
    \label{fig:fefrac_sed_comp}
\end{figure}

We also test here the importance of the metallic iron fraction. SEDs of different iron mass fractions are shown in Fig.~\ref{fig:fefrac_sed_comp} using the same two models as above. When there is no iron in the mix we see no feature at all: without a strong absorbing component in the optical there is practically no contrast in temperature between the atmosphere and denser layers below. Adding just a few percent of iron drastically changes the SED with the feature now visible. The transition between disk and its atmosphere is now more clearly defined with the atmosphere hotter and the midplane colder as the inner rim now absorbs more heat. Increasing the iron fraction further does not change the feature brightness but it does cool the continuum as the inner rim becomes more opaque. The variation in the fraction of a factor of 2 (compared to 11\% used here) gives an overall difference within $\approx$5\% in spectral flux. Going beyond 30\%, however, starts to misshape the feature as iron opacities start to dominate larger grains even at mid-IR.

\section{Parameter exploration}\label{app:params}
\begin{figure*}[h]
    \centering
    \includegraphics[width=1\textwidth]{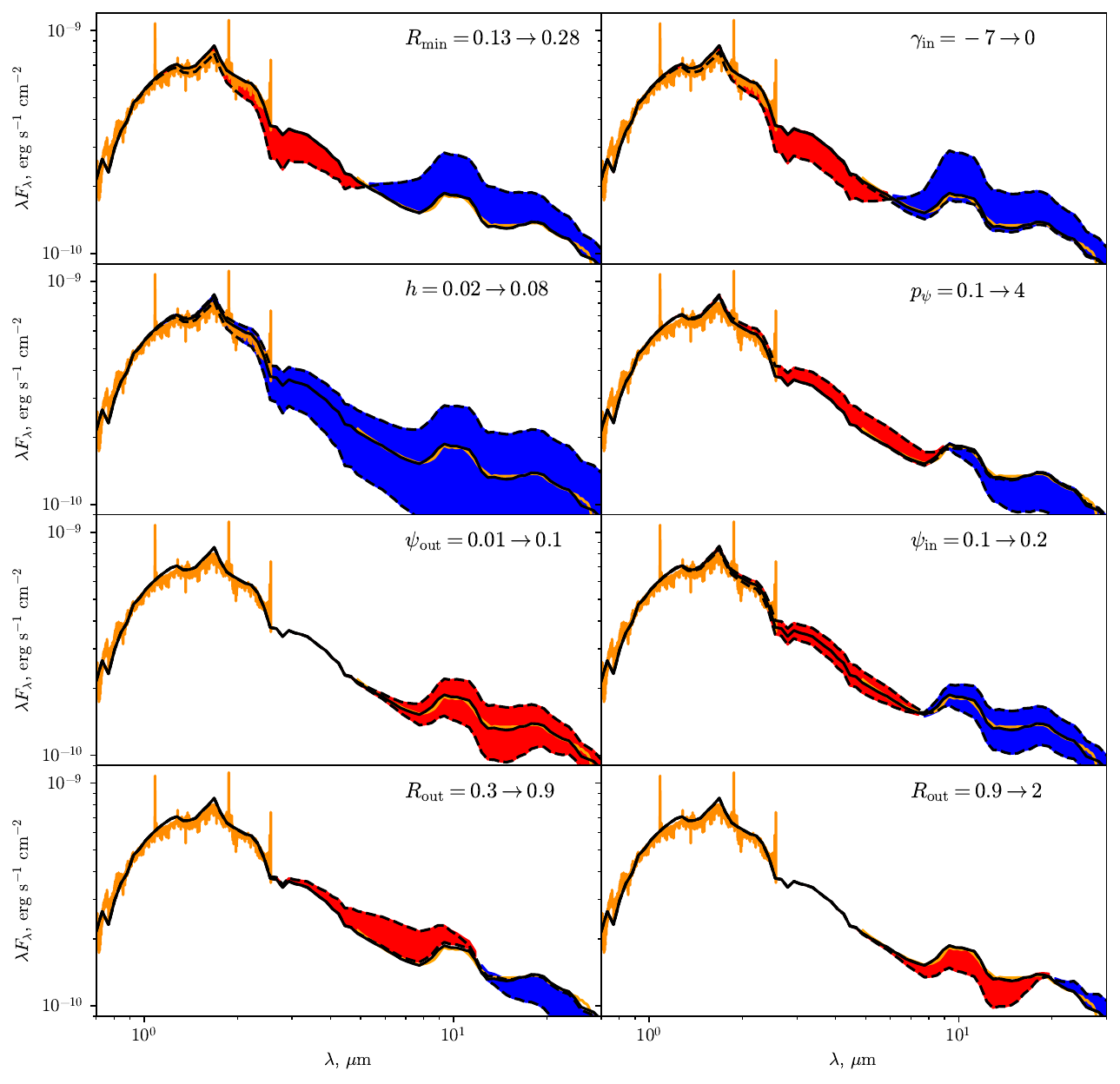}
    \caption{Effects of individual parameters used for fitting Epoch 2 onto the SED. The blue colored areas indicate where the flux is rising with increasing parameter value, the red areas indicate where the flux is decreasing with increasing parameter value. The solid orange lines are observations and the solid black line is the best fit model, all for Epoch 2. The dashed black lines show the spectra of corresponding to the most extreme parameter values we used.}
    \label{fig:analytics_ep2}
\end{figure*}

\begin{figure*}[h]
    \centering
    \includegraphics[width=1\textwidth]{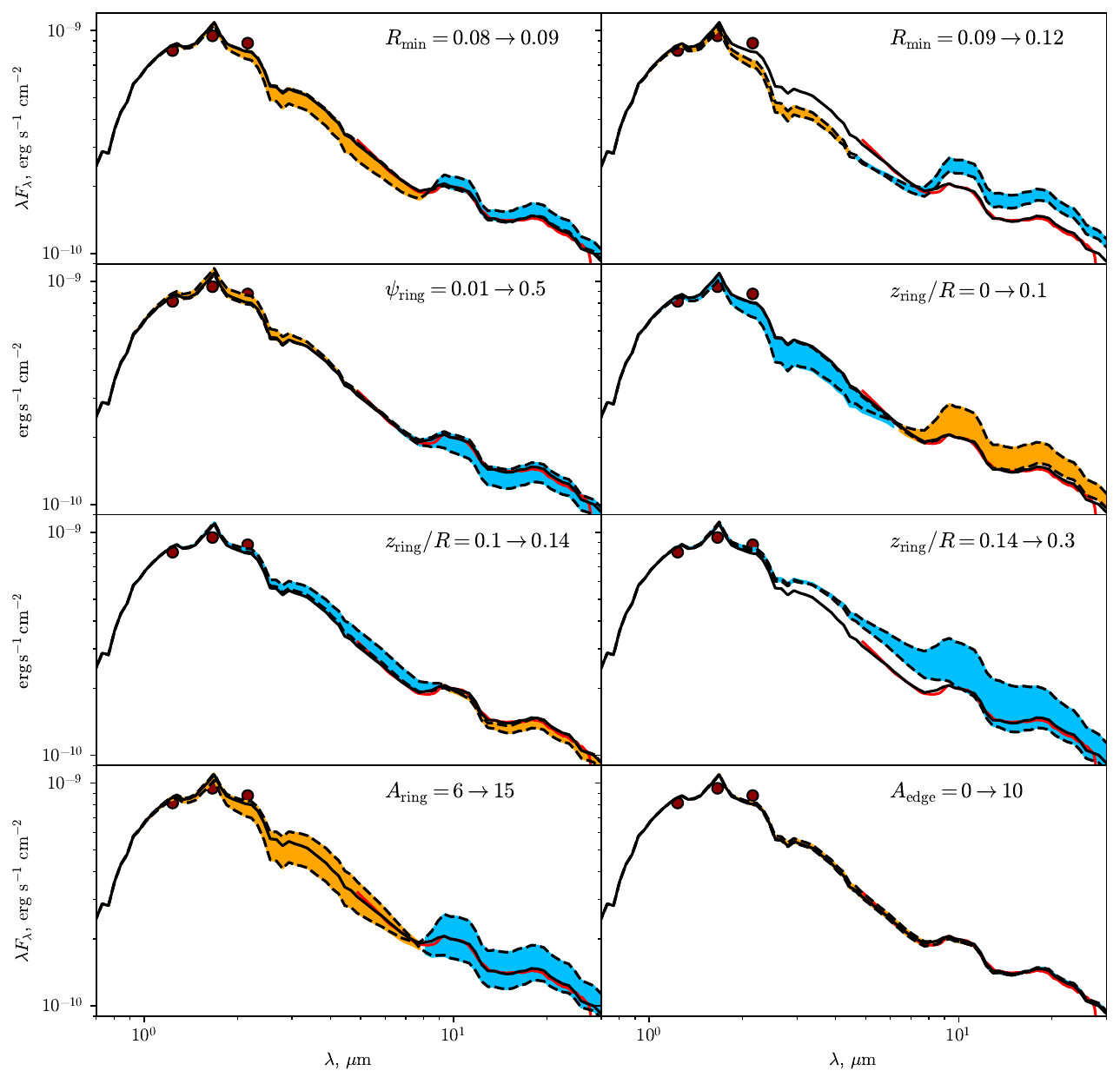}
    \caption{Same as Fig.~\ref{fig:analytics_ep2} but for Epoch 1. As there is no IRTF spectrum at Epoch 1, JHK photometry points are provided instead. Blue is replaced by light blue and red is replaced by orange.}
    \label{fig:analytics_ep1}
\end{figure*}

Here we present the effects of the individual parameters that we used for fitting all epochs on the SED. Fig.~\ref{fig:analytics_ep2} and Fig.~\ref{fig:analytics_ep1} illustrate these effects for Epoch 2 and Epoch 1 parameters, respectively. All spectra were obtained by running models that deviate from the best fit models for their respective Epochs by a single parameter. 

Starting with Fig.~\ref{fig:analytics_ep2}, the first two parameters ($R_{\rm min}$ and $\gamma_{\rm in}$) define the inner rim and have a similar effect. Increasing the inner radius $R_{\rm min}$ cools the inner rim, shifting its contribution to longer wavelengths, and slightly increases the grazing angle at the inner rim as the change in the flaring parameter must now happen over a smaller distance (Eq.~\ref{eq:varflar}). Increasing $\gamma_{\rm in}$ makes the inner rim more diffuse and optically thin, so instead of a wall at a single temperature we see more contributions from further radii. An important distinction between the effect of varying $\gamma_{\rm in}$ and $R_{\rm min}$ is that it changes the silicate feature shape, making it stronger with its increase. That, too, is a consequence of a decrease in optical depth.

The remaining five of these parameters end up determining one variable, the scale height $H$, which in turn determines the temperature ($H\propto \sqrt{T}$ under the hydrostatic isothermal assumption). The aspect ratio $h$ is directly linked to the scale height $H\propto h$, hence increasing it increases the temperature of the whole disk and its emission. A similar effect is achieved through $\psi_{\rm out}$ as $\log{H} \propto\psi\log{\dfrac{R}{R_c}}$. In the emitting area of interest $\log{\dfrac{R}{R_c}} < 0$, which leads to a decrease of $H$ with $\psi$. Further areas, however, become hotter as the grazing angle and scale height increase there, hence the change of shape and the narrowing of the change range at longer wavelengths. The grazing angle in the inner disk, which heavily affects its heating, is mainly determined by $\psi'(R) \propto p_\psi(\psi_{\rm out} - \psi_{\rm in}) (R - R_{\rm min})^{p_\psi-1}(R_{\rm out} - R_{\rm min})^{-p_\psi}$. Both flaring parameters have an impact on it through their difference. Increasing $\psi_{\rm out}$ reduces the grazing angle and, thus, the flux from the inner disk. However, it does not have an impact on the inner rim, so it affects only the mid-IR range. The inner flaring parameter $\psi_{\rm in}$, in contrast, increases the grazing angle and additionally reduces the shadowing of the outer disk. But it decreases the scale height and temperature of the inner rim. The flaring parameter gradient $p_\psi$ steepens the grazing angle similarly as evident from the Eq.~\ref{eq:varflar}. The outer radius $R_{\rm out}$, as can be seen from the prior expression for $\psi'(R)$, has the opposite effect and reduces the grazing angle with its increase. However, it also expands the affected emitting area outwards, which reduces shadowing and shifts the pivotal point. Even though in Fig.~\ref{fig:analytics_ep2} we split them into two representative ranges, each seeming to have a single pivot point, in reality the pivot point always monotonically moves toward longer wavelengths with $R_{\rm out}$.

Moving to parameters for other Epochs in Fig.~\ref{fig:analytics_ep1}, these parameters determine the properties of the inner dust ring, which provides short wavelength ($<7\,\mu$m) flux and shadowing for the rest of the disk. From the change to the inner radius of the ring $R_{\rm min}$, we can see that the main contribution to the $<7\,\mu$m flux comes from the very edge at 0.08-0.09\,au and reducing the ring further just reduces shadowing. The vertical width of the ring, controlled by $\psi_{\rm ring}$, impacts the $<7\,\mu$m flux very little as the ring is optically thin and is fully visible at all values. But the narrowing of the ring naturally reduces the shadowed area, hence increasing the $>7\,\mu$m flux. The position of the ring has an impact only on the shadowing. Around $z/R\approx0$ it shadows the 0.13\,au rim but not the atmosphere emitting the silicate feature. Interestingly, at $z_{\rm ring}/R=0$ the SED is very similar to the SED of the model with no ring, which means that the ring and the 0.13\,au rim have similar contributions to the $<7\,\mu$m flux. As we move the ring up both the 0.13\,au rim and the ring start to contribute, while the disk atmosphere gets more and more shadowed. Around $z/R\approx0.1-0.14$ we reach a transitional area where the ring center covers the main emitting region of the silicate feature and beyond $z/R\approx0.14$ it just reduces the shadowing. The surface density reduction factors $A_{\rm ring}$ and $A_{\rm edge}$ have a similar effect to $R_{\rm min}$. $A_{\rm ring}$ regulates the amount of dust in the main body of the ring, which gives it a more profound effect on $<7\,\mu$m flux and shadowing. That is why during fitting we opted to fix $R_{\rm min}$ at 0.08\,au and instead manipulate $A_{\rm ring}$. $A_{\rm edge}$, in turn, has a very delicate effect of reducing solely the $<7\,\mu$m flux, which was useful for refining the fits.

\end{appendix}
\end{document}